\documentclass[11pt]{amsart}

\usepackage[T1]{fontenc}
\usepackage{lmodern}
\usepackage{microtype}

\usepackage{algorithm}
\usepackage{algpseudocode}

\usepackage{graphicx}
\usepackage{subcaption}
\usepackage{xcolor}

\usepackage{booktabs}
\usepackage{array}
\usepackage{tabularx}

\usepackage{multirow}
\usepackage{tikz}

\usepackage{aliascnt}
\usepackage[colorlinks=true,linkcolor=blue,citecolor=blue,urlcolor=blue]{hyperref}
\usepackage[nameinlink,noabbrev]{cleveref}

\usepackage[margin=1.2in]{geometry}

\usepackage{enumitem}

\usepackage[colorlinks=true,linkcolor=blue,citecolor=blue,urlcolor=blue]{hyperref}

\usepackage{etoolbox}

\makeatletter
\patchcmd{\abstract}
    {\item[\hskip\labelsep\scshape\abstractname.]}
    {\item[] {\centering\bfseries\abstractname\par}
     \vspace{4pt}\noindent}
    {}{}
\makeatother

\makeatletter
\patchcmd{\@setauthors}
    {\MakeUppercase{\authors}}
    {\authors}
    {}{}
\makeatother

\usepackage[nameinlink,noabbrev]{cleveref}

\newcommand{\E}{\mathbb{E}}
\newcommand{\Prob}{\mathbb{P}}

\crefname{proposition}{proposition}{propositions}
\Crefname{proposition}{Proposition}{Propositions}
\numberwithin{equation}{section}

\theoremstyle{plain}

\newtheorem{theorem}{Theorem}[section]

\newaliascnt{lemma}{theorem}
\newtheorem{lemma}[lemma]{Lemma}
\aliascntresetthe{lemma}

\newaliascnt{proposition}{theorem}
\newtheorem{proposition}[proposition]{Proposition}
\aliascntresetthe{proposition}

\newaliascnt{corollary}{theorem}

\aliascntresetthe{corollary}

\theoremstyle{definition}

\newaliascnt{definition}{theorem}
\newtheorem{definition}[definition]{Definition}
\aliascntresetthe{definition}

\newaliascnt{notation}{theorem}
\newtheorem{notation}[notation]{Notation}
\aliascntresetthe{notation}

\newaliascnt{assumption}{theorem}

\aliascntresetthe{assumption}

\newaliascnt{example}{theorem}

\aliascntresetthe{example}

\theoremstyle{remark}

\newaliascnt{remark}{theorem}
\newtheorem{remark}[remark]{Remark}
\aliascntresetthe{remark}

\crefname{theorem}{theorem}{theorems}
\Crefname{theorem}{Theorem}{Theorems}

\crefname{lemma}{lemma}{lemmas}
\Crefname{lemma}{Lemma}{Lemmas}

\crefname{proposition}{proposition}{propositions}
\Crefname{proposition}{Proposition}{Propositions}

\crefname{corollary}{corollary}{corollaries}
\Crefname{corollary}{Corollary}{Corollaries}

\crefname{definition}{definition}{definitions}
\Crefname{definition}{Definition}{Definitions}

\crefname{notation}{notation}{notations}
\Crefname{notation}{Notation}{Notations}

\crefname{assumption}{assumption}{assumptions}
\Crefname{assumption}{Assumption}{Assumptions}

\crefname{example}{example}{examples}
\Crefname{example}{Example}{Examples}

\crefname{remark}{remark}{remarks}
\Crefname{remark}{Remark}{Remarks}

\title{Layer-Wise Folding and Truncated Unfolding of Regular Graphs}

\author[Ben Yahia, Delavenne, Khannouchi]{%
    \begin{tabular}{@{}c@{}}
        \large
        Wassel Ben Yahia\textsuperscript{1},
        Hugo Delavenne\textsuperscript{2,3} and
        Haitam Khannouchi\textsuperscript{1}\\[10pt]
        \normalsize
        \textsuperscript{1}École Polytechnique,
        Institut Polytechnique de Paris\\
        \normalsize
        \textsuperscript{2}LIX, École Polytechnique,
        Institut Polytechnique de Paris\\
        \normalsize
        \textsuperscript{3}Inria
    \end{tabular}
}

\date{}

\begin{document}

\maketitle
\pagestyle{plain}

\begin{abstract}

Motivated by graph folding techniques used in Interactive
Oracle Proofs of Proximity, we study a layer-wise notion
of foldability for regular graphs. We show that perfect
regular rooted trees admit such a folding after a suitable
modification, and that any connected regular graph can
be unfolded into a tree with this property. For random
regular graphs with $N$ vertices and fixed degree, we
obtain an $O(N\log N)$ bound on the size of the full
unfolding. We further show that truncating the unfolding
reduces its size to $O(N\log\log N)$ while the expected
proportion of unrepresented vertices tends to zero.
\end{abstract}

\section{Introduction}

Interactive Oracle Proofs of Proximity (IOPPs) are
interactive protocols that allow a verifier to test
whether a word is close to an error-correcting code
while querying only a small number of its coordinates.
They play an important role in the construction of
hash-based Succinct Non-interactive Arguments of Knowledge
(SNARKs), where efficient proximity testing is a key
component.

The main existing IOPPs are proximity tests for (constrained) Reed-Solomon codes~\cite{BenSasson2018FRI,ACFY24,ACFY25}, or for foldable codes~\cite{ZCF24}.
They consist in successively reducing testing proximity to a smaller code by \emph{folding} the vector to be tested, that is deriving two vectors of same smaller size and randomly linearly combining them.

Inspired by this approach, Delavenne et al. \cite{Delavenne_Medevielle_Roussel_2025} introduced the Flowering
protocol, an IOPP for codes defined on regular graphs.
Instead of folding polynomials as in FRI, their
construction relies on cutting a graph into two
isomorphic subgraphs. The corresponding words can
then be combined through a folding operation,
reducing the proximity-testing problem to a code
defined on a smaller graph. By repeating this
procedure, the graph is eventually reduced to a
single vertex with loops, called a flower.

This construction was subsequently generalized in \cite{Delavenne_Lallemand_2025}, where
the Flowering protocol was extended to codes defined on Cayley
graphs. Their approach allows a graph to be covered
by several isomorphic cut-graphs, which may overlap,
providing a more general framework for graph folding. However, the soundness claims of both the original
Flowering protocol and its generalization were subsequently shown to be false~\cite{Del26}.

Motivated by these works, we explore a different approach to graph folding, in which the decomposition into isomorphic cut-graphs is required to preserve a given layering. Our goal is to understand how this additional constraint affects the possibility of folding regular graphs, and whether it can be useful for constructing foldable representations of more general graphs. In particular, we investigate tree-based constructions as a way to obtain such representations, while considering the trade-off between their size and the extent to which they cover the original graph.

\section{Preliminaries}

\subsection{Regular Indexed Multigraphs and Cut-Graphs}

\begin{definition}[Regular Indexed Multigraph (RIM)]
A \emph{$n$-RIM} $\Gamma = (V, E)$ is given by a set of vertices $V$ and a function $E : V \times [n] \to V$ such that for $(v, j) \in V \times [n]$, $E(v, j)$ is the neighbor of $v$ through the edge indexed $j$, and such that $E$ satisfies the well-definedness property: there is a permutation of $[n]$ denoted $j \mapsto \overline{j}$ such that
\[
\forall (v, j) \in V \times [n],\; E\bigl(E(v, j), \overline{j}\bigr) = v.
\]

\end{definition}
\begin{remark}
    This is an indexed version of the usual notion of an $n$-regular multigraph, allowing self-neighbors and repeated neighbors. The indexing simplifies the notation used for layer folding. 
\end{remark}

\begin{definition}[Cut-graph]
If $\Gamma = (V, E)$ is an $n$-RIM, for $V' \subseteq V$, define the \emph{cut-graph} $\operatorname{Cut}[\Gamma, V']$ as the indexed graph $\Gamma' = (V', E')$ where
\[
E' : (v, j) \mapsto 
\begin{cases}
E(v, j) & \text{if } E(v, j) \in V' \\
v & \text{otherwise}.
\end{cases}
\]
\end{definition}
\begin{definition}[RIM isomorphism]\label{def:iso}
Let $\Gamma = (V, E)$ and $\Gamma' = (V', E')$ be $n$-RIM. A bijection $\varphi : V \to V'$ together with a family of bijections $(\varphi_v : [n] \to [n])_{v \in V}$ forms an \emph{isomorphism} from $\Gamma$ to $\Gamma'$ if and only if
\[
\forall (v, i) \in V \times [n],\qquad \varphi(E(v, i)) = E'(\varphi(v), \varphi_v(i)).
\]
\end{definition}

It follows from \cref{def:iso} that two RIMs are isomorphic if they are equal up to renaming the vertices and reindexing the edges.

\subsection{Graph Layerings and Layer-Wise Foldability}
\begin{definition}[Layered form]

Let $\Gamma = (V, E)$ be a $n$-RIM. A \emph{layered form} of $\Gamma$ is a partition
\[
V = \bigsqcup_{j=1}^{m} W_j
\]
such that for every $v \in W_j$ and every $i \in [n]$,
\[
E(v,i) \in W_{j-1} \sqcup W_j \sqcup W_{j+1}.
\]

\end{definition}
Here and below, set $W_0=W_{m+1}=\emptyset$.

\begin{definition}[$k$-foldable]\label{def:foldable}
Let $\Gamma=(V,E)$ be an $n$-RIM and $k\ge2$. We say that $\Gamma$ is \emph{$k$-foldable} if there exist $V_1,\dots,V_k\subseteq V$ such that
\[
\bigcup_{i=1}^k V_i=V,
\]
and, for every $i\in[k]$, there is an isomorphism $\varphi_i:\operatorname{Cut}[\Gamma,V_i]\to\operatorname{Cut}[\Gamma,V_1]$. We call $(V_1,\dots,V_k)$ a \emph{folding cut collection}. If $|V_1|<|V|$, the folding is called \emph{proper}.
\end{definition}

\begin{definition}[Layer-wise $k$-foldable]
Let $\Gamma = (V, E)$ be an $n$-RIM with a layered form $(W_1, \dots, W_m)$. 
We say that $(\Gamma,W_1, \dots, W_m) $ is \emph{layer-wise $k$-foldable} if there exist $V_1, \dots, V_k \subseteq V$ such that $\bigcup_{i=1}^{k} V_i = V$, and for each $i \in \{1, \dots, k\}$, there exists an isomorphism $\varphi_i : \operatorname{Cut}[\Gamma, V_i] \to \operatorname{Cut}[\Gamma, V_1]$ such that
\[
\forall i \in [k],\; \forall j \in [m],\qquad \varphi_i(V_i \cap W_j) = V_1 \cap W_j.
\]
\end{definition}
In particular, layer-wise $k$-foldability implies $k$-foldability.
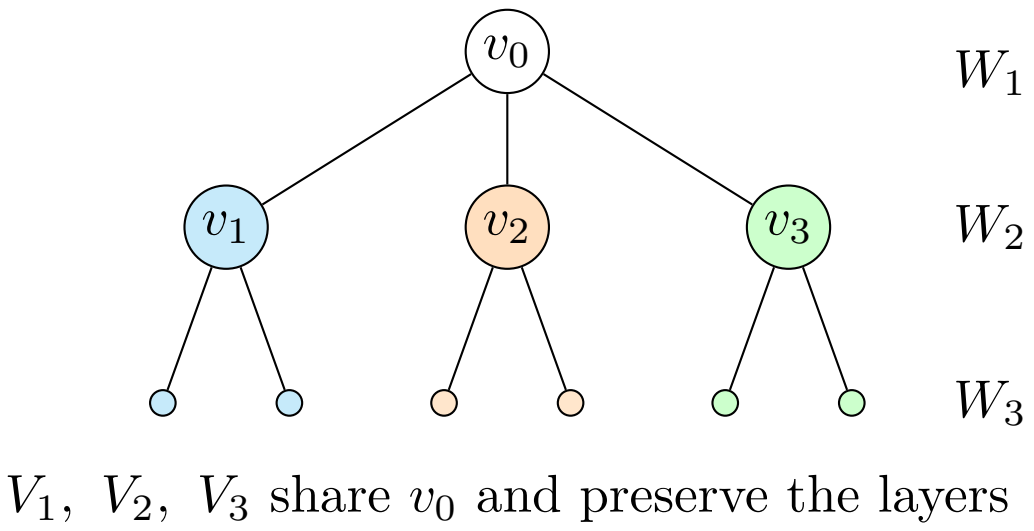
\begin{figure}[htbp]
\centering
\begin{tikzpicture}[scale=.93, every node/.style={circle,draw,inner sep=1.7pt,font=\small}]
\node (r) at (0,2.5) {$v_0$};
\node[fill=cyan!20] (a) at (-2,1.25) {$v_1$};
\node[fill=orange!25] (b) at (0,1.25) {$v_2$};
\node[fill=green!20] (c) at (2,1.25) {$v_3$};
\foreach \p/\x/\color in {a/-2/cyan,b/0/orange,c/2/green}{
  \draw (r)--(\p);
  \node[fill=\color!20] (\p l) at ({\x-.45},0) {};
  \node[fill=\color!20] (\p r) at ({\x+.45},0) {};
  \draw (\p)--(\p l) (\p)--(\p r);
}
\node[draw=none,rectangle] at (0,-.68) {$V_1,\ V_2,\ V_3$ share $v_0$ and preserve the layers};
\node[draw=none,rectangle,anchor=west] at (3.1,2.35) {$W_1$};
\node[draw=none,rectangle,anchor=west] at (3.1,1.25) {$W_2$};
\node[draw=none,rectangle,anchor=west] at (3.1,0) {$W_3$};
\end{tikzpicture}
\caption{Illustration of a layer-wise $3$-folding of a perfect regular rooted tree. The three cut-graphs are isomorphic and the isomorphisms preserve the layers. Loops at the leaves and loops created by cutting are omitted for clarity.}
\label{fig:folding}
\end{figure}

\section{Folding and Unfolding Constructions}

In this section We first establish layer-wise folding for perfect regular rooted trees. We then give an unfolding construction for finite regular graphs.

\subsection{Layer-Wise Folding of Regular Rooted Trees}

\begin{definition}[Regular rooted tree]\label{def:regtree}
An \emph{$n$-regular rooted tree} is a rooted tree in which the root and every other internal vertex have degree $n$, while every leaf has degree $1$. We say that such a tree is \emph{perfect} if all its leaves are at the same distance from the root. We assume that the tree has positive depth.
\end{definition}

\begin{definition}[Regular tree with loops]\label{def:looptree}
Let $T$ be an $n$-regular rooted tree. The \emph{regular tree with loops} associated with $T$, denoted $T^\circ$, is the graph obtained by adding $n-1$ loops to each leaf of $T$.
\end{definition}

\begin{theorem}\label{thm:tree}
Let $T$ be a perfect $n$-regular rooted tree of positive depth, with $n\geq 2$. Then $T^{\circ}$ is properly layer-wise $n$-foldable.
\end{theorem}

\begin{proof}
We give two different proofs to this result. Starting with a combinatorial approach, then a purely algebraic approach.

\textbf{Combinatorial Proof}

Let $v_0$ be the root. Define the layers by
\[
W_1=\{v_0\},\qquad
W_i=\{v\in V(T):d(v,v_0)=i-1\},\quad 2\leq i\leq m,
\]
where $d(v,v_0)$ is the graph distance (the number of edges in the unique path from $v$ to $v_0$). Denote the $n$ distinct children of the root by
\[
\{v_1,\dots,v_n\}=\{E(v_0,j):j\in[n]\}.
\]
For $j\in[n]$, define $V_j$ as the root together with the descendants of $v_j$. Equivalently,
\begin{enumerate}
\item $V_j\cap W_1=\{v_0\}$;
\item $V_j\cap W_2=\{v_j\}$;
\item for $3\leq i\leq m$,
\[
V_j\cap W_i=\{v\in W_i:\text{$v$ has a parent in $V_j\cap W_{i-1}$}\}.
\]
\end{enumerate}
It is clear that $\bigcup_{j=1}^{n}V_j=V(T)$.

Fix $j\in[n]$. Define $\phi_j:V_j\to V_1$ recursively by $\phi_j(v_0)=v_0$, $\phi_j(v_j)=v_1$, and
\[
\phi_j(F(v,k))=F(\phi_j(v),k),\qquad 1\leq k\leq n-1,
\]
for every non-leaf $v\in V_j\setminus\{v_0\}$, where $F(v,k)$ is the $k$-th child of $v$ in a fixed ordering. Because the rooted tree is perfect, all these child maps are defined at matching levels, and $\phi_j$ is a layer-preserving bijection.

It preserves internal parent-child edges, the self-neighbor slots at leaves, and the self-neighbor slots at the root created by cutting the other $n-1$ root branches. By choosing the corresponding local permutations of edge indices, it therefore defines an isomorphism
\[
\operatorname{Cut}[T^{\circ},V_j]\longrightarrow
\operatorname{Cut}[T^{\circ},V_1].
\]

\textbf{Algebraic Proof}
Let $v_0$ be the root of $T$, and let
$v_1,\ldots,v_n$ be its children, as in the
combinatorial proof. Let $d=m-1$ be the depth
of $T$.

Consider the group
$$
G=\langle s_1,\ldots,s_n
\mid s_1^2=\cdots=s_n^2=e\rangle,
$$
the free product of $n$ copies of $\mathbb Z_2$.
Its Cayley graph $\operatorname{Cay}(G,S)$, with
$S=\{s_1,\ldots,s_n\}$, is an infinite
$n$-regular tree \cite{MiriKschischang2001}.

Since $T$ is a perfect $n$-regular rooted tree
of depth $d$, we may identify it with the ball
of radius $d$ centered at the identity $e$.
We identify the root $v_0$ with $e$, and every
other vertex has a unique reduced expression
$$
v=s_{i_1}s_{i_2}\cdots s_{i_r},
\qquad 1\leq r\leq d,
$$
where consecutive generators are distinct.

For each $j\in[n]$, define
$$
V_j=\{v_0\}\cup
\left\{
s_{i_1}\cdots s_{i_r}:
1\leq r\leq d,\quad
i_1=j,\quad
i_k\neq i_{k+1}
\right\}.
$$
Thus, $V_j$ consists of the root together
with all reduced words beginning with $s_j$.
These sets cover $V(T)$ and intersect
pairwise only at the root.

For each $j\in[n]$, choose a permutation
$\sigma_j$ of $[n]$ satisfying
$\sigma_j(j)=1$. This permutation induces
an automorphism $\alpha_j$ of $G$ given by
$$
\alpha_j(s_i)=s_{\sigma_j(i)}.
$$
We define
$$
\varphi_j(v)=
\begin{cases}
v_0, & \text{if } v=v_0,\\
\alpha_j(v), & \text{otherwise}.
\end{cases}
$$
Thus, the root is handled separately, while
$\alpha_j$ maps the branch descending from
$v_j$ bijectively onto the branch descending
from $v_1$.

Since $\alpha_j$ preserves word length,
$\varphi_j$ preserves the layers $W_i$.
It remains to check that it induces an
isomorphism between the corresponding
cut-graphs.

For internal vertices other than the root,
the adjacency is preserved by the Cayley
graph automorphism.

At the root $v_0$, cutting $T^\circ$ to $V_j$
keeps only the edge connecting $v_0$ to $v_j$
and replaces the other $n-1$ edges with
self-neighbor slots. Since
$\varphi_j(v_0)=v_0$ and
$\varphi_j(v_j)=v_1$, these adjacencies
are preserved.

Finally, every leaf of $T^\circ$ has one
neighbor corresponding to its parent and
$n-1$ self-neighbor slots. Since
$\alpha_j$ maps leaves to leaves and
preserves parent-child edges, these
adjacencies are also preserved.

Therefore, after a suitable local
reindexing of edges, $\varphi_j$ induces
an isomorphism
$$
\operatorname{Cut}[T^\circ,V_j]
\cong
\operatorname{Cut}[T^\circ,V_1].
$$
Hence, $T^\circ$ is layer-wise
$n$-foldable. Since $n\geq 2$ and $T$
has positive depth, $V_1$ is a proper
subset of $V(T)$, so the folding is proper.
\end{proof}

\begin{remark}[Size of the folding pieces]
In the construction above, the sets
$V_1,\ldots,V_n$ have equal cardinality and
intersect pairwise only at the root. Therefore, we have :
\[
|V(T)|=1+n(|V_1|-1), 
\]
and hence
\[
|V_1|=1+\frac{|V(T)|-1}{n}.
\]
In particular, the folding reduces the number
of vertices by a factor approaching $n$ as
the depth of the tree increases.
\end{remark}

\subsection{Unfolding Regular Graphs into Foldable Trees}

Let $\Gamma$ be a connected $n$-regular multigraph with $N$ vertices. Loops and multiple edges are allowed, and an ordinary loop contributes two to the degree. We construct an $n$-regular tree, denoted by $T_\Gamma$, by duplicating vertices of $\Gamma$ according to an unfolding procedure:
\begin{enumerate}
\item Choose an arbitrary vertex $v_0\in V$ as the root of $T_\Gamma$ and add its $n$ neighbors as children of $v_0$, counted with their edge multiplicities.
\item Recursively, at depth $i$, for each leaf of the tree constructed up to depth $i$, add its remaining $n-1$ neighbors as children. More precisely, exclude only the edge used to reach the current vertex; if the same original vertex is encountered more than once, retain distinct copies in the tree. In the presence of loops or parallel edges, different incident edges are treated separately.
\item Continue the process until depth $\operatorname{diam}(\Gamma)$; that is, expand the vertices at depths strictly smaller than $\operatorname{diam}(\Gamma)$.
\end{enumerate}
The endpoint map from $T_\Gamma$ to $\Gamma$ is surjective: any vertex of $\Gamma$ is reached by a shortest path from $v_0$ of length at most $D$. In particular, $T_\Gamma$ is perfect and its loop-completion is layer-wise $n$-foldable by \cref{thm:tree}.

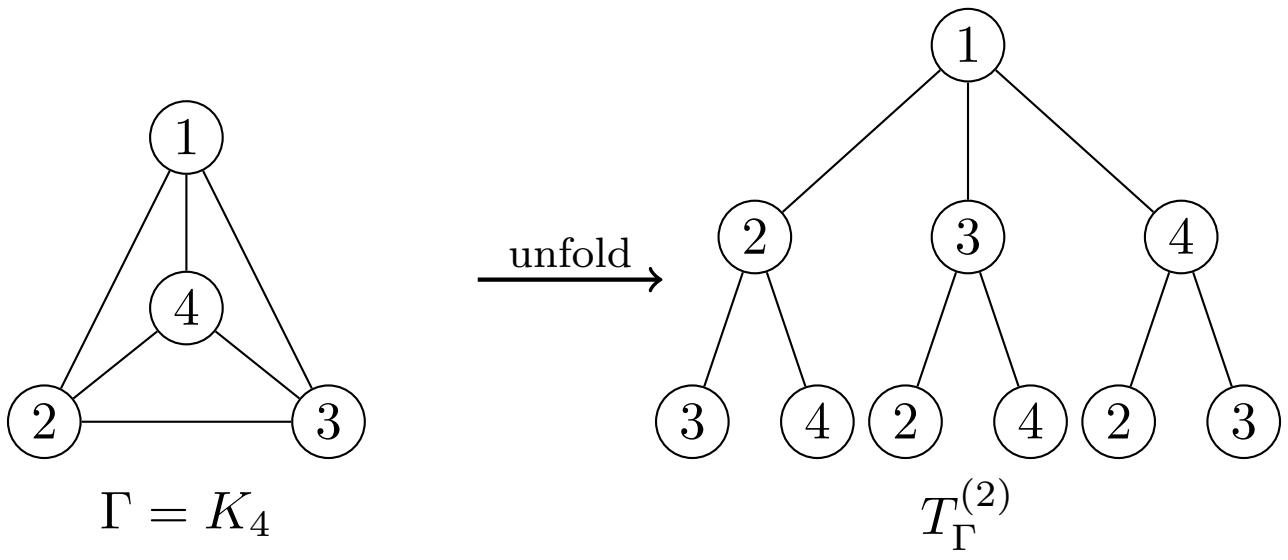
\begin{figure}[htbp]
\centering
\begin{tikzpicture}[scale=.94, every node/.style={circle,draw,inner sep=2pt,font=\small}]
\node (x1) at (0,2) {$1$};\node (x2) at (-1,0) {$2$};\node (x3) at (1,0) {$3$};\node (x4) at (0,.8) {$4$};
\foreach \u/\v in {x1/x2,x1/x3,x1/x4,x2/x3,x2/x4,x3/x4}{\draw (\u)--(\v);}
\node[draw=none,rectangle] at (0,-.65) {$\Gamma=K_4$};
\draw[->,thick] (2.05,1)--(3.35,1) node[midway,above,draw=none,rectangle,font=\scriptsize] {unfold};
\node (r) at (5.5,2.65) {$1$};
\node (a) at (4,1.3) {$2$};\node (b) at (5.5,1.3) {$3$};\node (c) at (7,1.3) {$4$};
\foreach \p in {a,b,c}{\draw (r)--(\p);}
\node (al) at (3.56,0) {$3$};\node (ar) at (4.44,0) {$4$};
\node (bl) at (5.06,0) {$2$};\node (br) at (5.94,0) {$4$};
\node (cl) at (6.56,0) {$2$};\node (cr) at (7.44,0) {$3$};
\draw (a)--(al) (a)--(ar) (b)--(bl) (b)--(br) (c)--(cl) (c)--(cr);
\node[draw=none,rectangle] at (5.5,-.65) {$T_\Gamma^{(2)}$};
\end{tikzpicture}
\caption{Unfolding the $3$-regular graph $K_4$ to depth $2$. The same original vertex can occur several times in the tree, but its occurrences are distinct vertices of the unfolding.}
\label{fig:unfold}
\end{figure}

For an integer $\ell\ge1$, denote by $T_\Gamma^{(\ell)}$ the same construction stopped at depth $\ell$. We write $T_\Gamma=T_\Gamma^{(\operatorname{diam}(\Gamma))}$ for the full unfolding.

\begin{proposition}\label{prop:size}
Let $\Gamma$ be a connected $n$-regular multigraph on $N$ vertices, with $n\ge3$. Then for every integer $1\leq \ell \leq \operatorname{diam}(\Gamma)$,
\[
|T_\Gamma^{(\ell)}|
=1+\frac{n}{n-2}\bigl((n-1)^\ell-1\bigr) \]
Moreover, the vertices of $\Gamma$ occurring in $T_\Gamma^{(\ell)}$ are exactly those at distance at most $\ell$ from the root.
\end{proposition}

\begin{proof}
By construction, the root of $T_\Gamma^{(\ell)}$ has
$n$ children, and every vertex at depth
$1\leq k<\ell$ has exactly $n-1$ children. Thus,
\[
|T_\Gamma^{(\ell)}|
=1+n\sum_{i=0}^{\ell-1}(n-1)^i
=1+\frac{n}{n-2}\bigl((n-1)^\ell-1\bigr).
\]
Moreover, every vertex of $\Gamma$ at distance
at most $\ell$ from the root is reached by a
non-backtracking path of length at most $\ell$,
and every node of $T_\Gamma^{(\ell)}$ corresponds
to such a path. Hence the vertices represented
in $T_\Gamma^{(\ell)}$ are precisely those at
distance at most $\ell$ from the root.
\end{proof}

\subsection{Size Bounds for Unfoldings of Random Regular Graphs}

\begin{notation}[Random graph models]\label{not:random}
Fix $n\ge 3$ and $N\ge n+1$ such that $nN$ is even.
We consider two models of random $n$-regular graphs on the
labeled vertex set $\{1,\ldots,N\}$:

\begin{itemize}
    \item \textbf{Uniform simple model} $\mathcal{G}_{N,n}$ :
    We sample uniformly from the set of all labeled simple
    $n$-regular graphs on $N$ vertices. 
 \cite{wormald1999}.

    \item \textbf{Configuration model} $\mathcal{P}_{N,n}$ :
    We assign $n$ half-edges to each vertex and pair all
    $nN$ half-edges uniformly at random. The resulting
    $n$-regular multigraph, may contain loops and
    multiple edges. This is the regular-degree specialisation
    of the configuration model considered in
    \cite{vanDerHofstad2005}.
\end{itemize}

\end{notation}

\begin{remark}
Gao and Wormald \cite{gaowormald2017} give an algorithm
for uniformly sampling simple $n$-regular graphs on $N$
labeled vertices, with expected running time $O(Nn^3)$
when $n=o(\sqrt{N})$. This sampling complexity is
independent of the size of the unfolding studied below.
\end{remark}

\begin{proposition}
Let $\Gamma$ be a uniformly random connected simple $n$-regular graph on $N$ vertices, where $n\geq 3$ is fixed, and let $T_\Gamma$ be its unfolding as above. We have,
for every $\varepsilon>0$, asymptotically almost surely,
\[
|T_\Gamma|
\le
(2+\varepsilon)\frac{n^2(n-1)^2}{n-2}N\log N
=
O(n^3N\log N).
\]
\end{proposition}
\begin{proof}
By construction, $T_\Gamma$ has depth
$\operatorname{diam}(\Gamma)$. Thus, using \cref{prop:size}, \[|T_\Gamma| = 1+\frac{n}{n-2}\bigl((n-1)^{\operatorname{diam}(\Gamma)}-1\bigr) \]
By {\cite[Theorem~2.13]{wormald1999}}, for every $\varepsilon>0$,
asymptotically almost surely,
\[
\operatorname{diam}(\Gamma)
\le
1+
\left\lceil
\log_{n-1}\big((2+\varepsilon)nN\log N\big)
\right\rceil.
\]
Therefore,
\begin{align*}
|T_\Gamma|
&\le
\frac{n}{n-2}
(n-1)^{
1+
\left\lceil
\log_{n-1}\big((2+\varepsilon)nN\log N\big)
\right\rceil
}\\
&\le
\frac{n}{n-2}
(n-1)^{
2+
\log_{n-1}\big((2+\varepsilon)nN\log N\big)
}\\
&=
(2+\varepsilon)
\frac{n^2(n-1)^2}{n-2}
N\log N.
\end{align*}

Hence,
\[
|T_\Gamma|=O(n^3N\log N)
\]
asymptotically almost surely.
\end{proof}

\section{Efficient Truncated Unfolding of Random Regular Graphs}

The unfolding construction of $\Gamma$ into $T_\Gamma$ explores the graph up to depth $\operatorname{diam}(\Gamma)$. However, this procedure may be highly redundant, since the number of vertices in the tree grows exponentially with depth while the same vertices of $\Gamma$ may be encountered several times.

For random regular graphs, typical distances are of order $\log_{n-1}N$. This suggests truncating the unfolding at a depth $\ell<\operatorname{diam}(\Gamma)$ and bounding the number of original vertices lying at distance larger than $\ell$.

\subsection{Hopcount Asymptotics in Random Regular Graphs}

\begin{definition}[Hopcount]
We call the \emph{hopcount}, denoted by $H_N$,
the graph distance between two distinct vertices chosen uniformly at random from a graph $\Gamma_N \in \mathcal{P}_{N,n}$.
\end{definition}

The paper 
\cite{vanDerHofstad2005}
studies hopcount asymptotics in a configuration model with independent identically distributed degrees and finite variance. By specializing their result to our uniform configuration model, we get the following results.

\begin{lemma}[Hopcount tail \cite{vanDerHofstad2005} ] \label{lem:tail}
Fix $n\ge3$ and $\alpha>0$. There exists $\eta>0$ sufficiently small such that, for integers $0\le k\le\eta\log_{n-1}N$,
\[
\Prob\bigl(H_N>\lfloor\log_{n-1}N\rfloor+k\bigr)
=\exp\bigl(-\kappa(n-1)^{a_N+k}\bigr)
+O\bigl((\log N)^{-\alpha}\bigr),
\]
where
\[
\kappa=\frac{n}{n-2},\qquad
a_N=\lfloor\log_{n-1}N\rfloor-\log_{n-1}N\in(-1,0].
\]
The statement applies to the configuration model with constant degree $n$.
\end{lemma}

\begin{proof}
Specialize Equation~(1.9) of 
\cite{vanDerHofstad2005} 
to the degree distribution concentrated at $n$. In its notation the mean degree is $\mu=n$, the excess branching factor is $\nu=n-1$, and the limiting branching-process variable equals $1$ almost surely. The resulting estimate is the displayed formula. 
\end{proof}

\subsection{Expected Number of Unrepresented Vertices}

\begin{proposition}\label{prop:omitted}
Fix $n\ge3$ and $\alpha>0$, and let $N_{>\ell}$ denote the number of vertices at distance strictly larger than $\ell$ from vertex $1$ in $\Gamma_N$. For $\ell=\lfloor\log_{n-1}N\rfloor+k$, where $0\le k\le\eta\log_{n-1}N$, 

\[
\E[N_{>\ell}]
=(N-1)\left(\exp\bigl(-\kappa(n-1)^{a_N+k}\bigr)
+O\bigl((\log N)^{-\alpha}\bigr)\right).
\]
Consequently, for any fixed $\alpha>0$, if $k=\lfloor\eta\log_{n-1}N\rfloor$, then $\E[N_{>\ell}]=O\bigl(N(\log N)^{-\alpha}\bigr)$.
\end{proposition}
\begin{proof}
By definition,
\[
N_{>\ell}=\sum_{j=2}^{N}\mathbf 1_{\{d(1,j)>\ell\}}.
\]
Taking expectations and using symmetry among the labeled vertices,
\[
\E[N_{>\ell}]=(N-1)\Prob(H_N>\ell).
\]
Now apply \cref{lem:tail}. For $k=\lfloor\eta\log_{n-1}N\rfloor$, the bound $(n-1)^{a_N+k}\ge c_nN^\eta$ holds for a constant $c_n>0$, so the exponential term is smaller than any fixed negative power of $\log N$.
\end{proof}

\subsection{Truncated Unfolding of Random Regular Graphs}

\begin{theorem}[Truncated unfolding]\label{thm:truncate}
Fix $n\ge3$ and $\alpha>0$. In the configuration model, there exists a sequence of integers
\[
\ell_N=\lfloor\log_{n-1}N\rfloor+O(\log\log\log N)
\]
such that
\[
|T_{\Gamma_N}^{(\ell_N)}|=O(N\log\log N),\qquad
\E[N_{>\ell_N}]=O\bigl(N(\log N)^{-\alpha}\bigr).
\]
Moreover, for every $\delta>0$,
\[
\Prob(N_{>\ell_N}>\delta N)
=O\bigl(\delta^{-1}(\log N)^{-\alpha}\bigr).
\]
The upper bounds on the omitted vertices also hold in the uniform simple $n$-regular graph model, with possibly different constants.
\end{theorem}
\begin{proof}
Apply \cref{lem:tail} with exponent $\alpha$. Choose a sufficiently large constant $A>0$ and set
\[
k_N=\left\lceil\log_{n-1}(A\log\log N)\right\rceil,
\qquad
\ell_N=\lfloor\log_{n-1}N\rfloor+k_N.
\]
For large $N$, $0\le k_N\le\eta\log_{n-1}N$ and $k_N=O(\log\log\log N)$. Since $(n-1)^{a_N}>1/(n-1)$,
\[
\exp\bigl(-\kappa(n-1)^{a_N+k_N}\bigr)
\le (\log N)^{-\kappa A/(n-1)}.
\]
Taking $A$ large enough and using \cref{prop:omitted} proves the expectation bound. On the other hand,
\[
|T_{\Gamma_N}^{(\ell_N)}|
\le\frac{n}{n-2}(n-1)^{\ell_N}
\le C_n N(n-1)^{k_N}
=O(N\log\log N).
\]
Markov's inequality yields the stated probability bound.

For the last assertion, let $S_N$ be the event that the configuration model is simple. For fixed $n$, $\Prob(S_N)$ tends to a strictly positive constant \cite{wormald1999}. Since the conditional law is uniform on labeled simple regular graphs,
\[
\E[N_{>\ell_N}\mid S_N]
\le\frac{\E[N_{>\ell_N}]}{\Prob(S_N)},
\]
and the same bound transfers. Markov's inequality then gives the corresponding high-probability conclusion. The deterministic tree-size bound holds in either model.
\end{proof}

\begin{remark}[Trade-off]
A truncated unfolding includes precisely the vertices at distance at most $\ell$ from the chosen root, but may omit some original vertices. Increasing $\ell$ reduces the number omitted at the cost of more repeated copies in the tree. For fixed degree, \cref{thm:truncate} shows that choosing a depth only $O(\log\log\log N)$ above $\log_{n-1}N$ makes the expected missing fraction vanish while keeping the number of tree vertices of order at most $N\log\log N$. 
\end{remark}

\section{Conclusion and Open Problems}

In this paper, we studied a layer-wise approach to graph
folding, motivated by the Flowering protocol. We showed
that perfect regular rooted trees admit such a folding
after completing their leaves with loops, and that any
finite connected regular graph can be unfolded into a
tree with this property. For random regular graphs, we
further showed that truncating the unfolding can reduce
its size to $O(N\log\log N)$ while leaving only a vanishing expected proportion of vertices unrepresented.

\Cref{tab:comparison} compares our construction with
previous graph folding approaches. While the original
Flowering construction achieves a linear vertex bound
on a restricted family of Cayley graphs, its subsequent
generalization extends the construction to arbitrary
Cayley graphs at the cost of a logarithmic overhead.
Our approach provides a foldable representation of
random regular graphs of size $O(N\log\log N)$,
at the expense of omitting an asymptotically vanishing
expected fraction of the original vertices.

\begin{table}[htbp]
    \centering
    \footnotesize
    \setlength{\tabcolsep}{4pt}
    \renewcommand{\arraystretch}{1.3}
    \begin{tabular}{@{}llcc@{}}
        \toprule
        \textbf{Construction}
        & \textbf{Graph family}
        & \textbf{Vertex bound}
        & \textbf{Coverage} \\
        \midrule
        Original Flowering
        \cite{Delavenne_Medevielle_Roussel_2025}
        & Abelian Cayley graphs
        & $N$
        & Complete \\

        Flowering on Cayley graphs
        \cite{Delavenne_Lallemand_2025}
        & General Cayley graphs
        & $O(N\log N)$
        & Complete \\

        Layer-wise Folding with Truncated Unfolding
        & Random regular graphs
        & $O(N\log\log N)$
        & Almost complete \\
        \bottomrule
    \end{tabular}
    \caption{Comparison of graph folding constructions
    in terms of graph families, vertex bounds, and coverage.
    Here, $N$ denotes the number of vertices of the
    original graph.}
    \label{tab:comparison}
\end{table}

Several questions remain open. Can layer-wise foldings
be constructed directly on more general regular graphs,
without unfolding them into trees? Can the size of the
unfolding be further reduced while preserving coverage
of almost all vertices? Finally, it would be interesting
to investigate whether these constructions can be
adapted to the Flowering protocol to obtain efficient
proximity tests for codes on more general graphs.

\bibliographystyle{unsrt}
\bibliography{references}

\end{document}